\documentclass[final,5p,times,twocolumn,number]{elsarticle}
\biboptions{numbers,sort&compress}
\usepackage{graphicx}
\usepackage[figuresright]{rotating}
\usepackage{makecell}
\usepackage{bm,amsmath,amssymb}
\usepackage[mathscr]{eucal}
\usepackage{multirow}
\usepackage{xcolor}
\usepackage{mathrsfs}
\usepackage{mathtools}
\usepackage{slashed}
\usepackage{graphics}
\usepackage{subfigure}
\usepackage{dsfont}
\usepackage{longtable}
\usepackage{bbm} 
\usepackage{float}
\usepackage{tcolorbox}
\usepackage{lipsum}
\usepackage{cancel}
\usepackage{enumerate}
\usepackage{diagbox}
\usepackage[normalem]{ulem}
\usepackage[colorlinks=true,linkcolor=blue,citecolor=blue,urlcolor=blue]{hyperref}
\definecolor{lcolor}{rgb}{0.5,0,0}
\definecolor{citcolor}{rgb}{0,0.3,0.0}

\newcommand{\beq}{\begin{equation}}
\newcommand{\eeq}{\end{equation}}
\newcommand{\dd}{\mathrm{d}}

\newcommand{\ie}{\textit{i.e.}}
\newcommand{\eg}{\textit{e.g.}}
\newcommand{\raa}{R_{\rm AA}}

\journal{Physics Letters B}
\begin{document}
\begin{frontmatter}

\title{Heavy-Quark Transport in sQGP:
Kadanoff-Baym vs. Fokker-Planck}

\author[tamu]{Tharun Krishna}
\author[tamu]{Kaiyu Fu}
\author[kent]{Biaogang Wu}
\author[tamu]{Ralf Rapp}

\address[tamu]{Department of Physics and Astronomy
and Cyclotron Institute, Texas A\&M University,
College Station, TX 77843-3366, USA}

\address[kent]{Center for Nuclear Research,
Department of Physics, Kent State University,
Kent, Ohio 44242, USA}




\begin{abstract}
Heavy-quark (HQ) diffusion plays a central role in extracting transport properties of the strongly coupled quark-gluon plasma (sQGP) as produced in ultra-relativistic heavy-ion collisions. Taking advantage of the large HQ mass, $M$, the diffusion process is widely described by a Fokker-Planck (FP) equation, which, in particular, has the attractive feature that quantum effects induced by the sQGP can be encoded in the transport coefficients. However, for the case of charm quarks, the reliability of the underlying small-momentum transfer approximation has sometimes been questioned, especially for momenta that are well above the thermal scale. 
Here, we formulate HQ transport using a Kadanoff-Baym (KB) equation that incorporates the off-shell properties of the strongly coupled medium while retaining the full momentum transfer distribution.  
We solve the KB kinetic equation both directly at the distribution level and through a stochastic test-particle method for varying $M/T$ ratios and compare the results with the FP/Langevin approach. 
Employing transition rates from nonperturbative in-medium $T$-matrix interactions, we find that the KB and FP implementations lead to excellent agreement for bottom quarks up to high momenta, while for charm quarks discernible deviations only occur for momenta above 5\,GeV, at a level of 10\% or less. 
\end{abstract}
\end{frontmatter}


\section{Introduction}
\label{sec_intro}

The heavy charm and bottom quarks are unique probes of the strongly coupled quark-gluon plasma (sQGP) and its hadronization in ultra-relativistic heavy-ion collisions (URHICs). Although they are produced in hard processes (as the heavy-quark (HQ) mass is much larger than the nonperturbative scale of quantum chromodynamics (QCD), $M \gg \Lambda_{\rm QCD}$), their subsequent diffusion through the fireball at temperatures $T \ll M$ makes them sensitive probes of soft interactions in the QCD medium.
The latter hierarchy also suggests that their diffusion can be described as Brownian motion~\cite{Svetitsky:1987gq,GolamMustafa:1997id,Moore:2004tg,vanHees:2005wb}, which can be derived from an expansion of the Boltzmann equation in the momentum transfer, leading to the Fokker-Planck (FP) equation. The FP equation has the advantage that the quantum physics of the sQGP, such as its broad spectral functions, can be incorporated in the pertinent transport coefficients~\cite{Liu:2018syc}, which is not readily feasible for the quasiparticles with cross sections employed in conventional Boltzmann descriptions. From this perspective, the FP approach, typically realized via Langevin (LV) simulations, has broader applicability encompassing a strongly coupled medium~\cite{vanHees:2007me,He:2011qa,He:2014cla,Rapp:2018qla}.  
However, with the increase in precision of experimental data on heavy-flavor (HF) particles in URHICs, it becomes essential to scrutinize the theoretical accuracy of the transport simulations deployed in phenomenological calculations. 

Early studies already noted~\cite{Moore:2004tg} that microscopic calculations of the friction and momentum-diffusion coefficients do not necessarily satisfy the Einstein relation required for the correct thermal equilibrium limit, with deviations increasing at higher HQ momenta. This discrepancy can be remedied by enforcing this relation based on the friction coefficient, which is corroborated by comparisons to Boltzmann simulations using the same interaction~\cite{Rapp:2018qla}. However, ensuring the correct equilibrium limit does not guarantee that an FP evolution reproduces the non-equilibrium dynamics obtained from the full collision integral. Indeed, comparisons with full Boltzmann transport using either perturbative-QCD (pQCD) interactions~\cite{Das:2013kea,Rapp:2018qla} or the dynamical quasiparticle model with off-shell medium constituents~\cite{Sambataro:2020pge} have revealed appreciable deviations depending on the HQ mass and medium properties. More recent investigations with transport coefficients evaluated in $\mathcal{N}$=4 supersymmetric Yang-Mills (SYM) theory lead to even stronger deviations when comparing the FP approximation to the full distribution obtained from a Kolmogorov equation~\cite{Rajagopal:2026urq}.

In the present work, we revisit the accuracy of the FP approximation for HQ transport in a strongly coupled medium characterized by large collision rates. To this end, we employ the Kadanoff-Baym framework~\cite{Liu:2018syc} with self-consistent in-medium $T$-matrix interactions~\cite{Liu:2017qah}, 
as recently constrained by Wilson line correlators~\cite{Tang:2023tkm} from lattice QCD. Pertinent transport coefficients provide a fair description of open HF data at RHIC and the LHC without further tuning of transport parameters~\cite{Krishna:2025bll,Fu:2026pfm}. We compare the HQ evolution from the full collision integral, retaining the complete momentum transfer dependence and off-shell properties of the medium, with the FP/LV evolution for both charm- and bottom-quark interactions at various temperatures.

The remainder of our paper is organized as follows. In Sec.~\ref{sec:KB}, we introduce the KB transport equation and its numerical implementations. In Sec.~\ref{sec:transport}, we compare the KB transport results with the FP approximation by evaluating the nuclear modification factors, $\raa$, at the quark level in static media. We summarize and conclude in Sec.~\ref{sec:concl}.

\section{Kadanoff-Baym Equation for Heavy Quarks}
\label{sec:KB}
The strongly coupled nature of the QGP medium implies high collision rates of its constituents, which result in broad spectral functions for the thermal quarks and gluons. This feature is not present in quasiparticle approaches where the particles have a fixed energy at a given 3-momentum. 
However, such effects can be incorporated within the KB formalism of non-equilibrium quantum field theory~\cite{Danielewicz:1982kk}. In Ref.~\cite{Liu:2018syc}, the KB equation for HQ transport was derived, which made it possible to incorporate off-shell effects into the transport coefficients after a reduction to an FP equation. We briefly recapitulate this derivation here and then lay out 3 methods of solving 
the KB equation: a discretization at the distribution level (Sec.~\ref{ssec:direct}), a Monte Carlo test-particle method (Sec.~\ref{ssec:test}), and the FP approximation (Sec.~\ref{ssec:FP}). 

Starting from  the non-equilibrium HQ Green functions,
\beq
\begin{aligned}
G_Q^{<}(1,2) &= +i\left\langle
\psi_Q^\dagger(2)\psi_Q(1)
\right\rangle \, ,\\
G_Q^{>}(1,2) &= -i\left\langle
\psi_Q(1)\psi_Q^\dagger(2)
\right\rangle \,,
\end{aligned}
\eeq 
where  \(1=(t_1,\mathbf{x}_1)\) and \(2=(t_2,\mathbf{x}_2)\), a Wigner transform to energy-momentum variables, $p=(\omega,\mathbf{p})$, is performed 
to arrive at a time evolution equation,  
\begin{align}
&\frac{\partial}{\partial t}\left[\int \dd\omega G_Q^<(\omega,\textbf{p},t)\right]=
\int \dd\omega\Bigr\{i\Sigma_Q^{<}(\omega,\textbf{p},t)G_Q^>(\omega,\textbf{p},t)
\nonumber\\
& \quad \qquad \qquad \qquad \qquad - i\Sigma_Q^{>}(\omega,\textbf{p},t) G_Q^<(\omega,\textbf{p},t)\Bigr\} \ .
\label{eq:baymeq} 
\end{align}
The key ingredients are the 
HQ self-energies $\Sigma_Q^{<,>}$, which control the scattering into and out of a HQ state with momentum \(\mathbf{p}\), respectively. 
In the $T$-matrix approximation, the HQ self-energy $\Sigma_Q$ is obtained by closing the thermal light-quark line of the scattering amplitude~\cite{Liu:2017qah}. The corresponding lesser and greater self-energies, $\Sigma_Q^{<,>}$, are then given as~\cite{Danielewicz:1982kk}, 
\begin{align}
&\Sigma_Q^{<,>}(p)
=\mp\sum_i\int_{p',q,q'}(2\pi)^4
\delta^{(4)}(p+q-p'-q')
\nonumber\\
&\quad\times\left|T_{Qi}(p,q\vert p',q')\right|^2 G_Q^{<,>}(p')G_i^{>,<}(q)G_i^{<,>}(q'),
\label{eq:selfenergies}
\end{align}
where $q=(\nu,\mathbf q)$ is the 4-momentum of incoming thermal partons and the primed quantities are for outgoing partons, and
$\int_\ell\equiv\int\dd^4\ell/(2\pi)^4$.
The plus (minus) sign applies to a fermionic (bosonic) thermal parton, $i=q,\bar q (g)$, and $T_{Qi}(p,q\vert p',q')$ is the in-medium heavy-light scattering matrix for the process $Q(p)+i(q)\to Q(p')+i(q')$.
The HQ mass is conducive for a quasiparticle approximation for the incoming and outgoing HQ Green functions,
\beq
G^{<,>}_Q(p,t)= \pm i (2\pi)\delta(\omega-E_Q(\mathbf{p}))f_Q^{<,>}(\mathbf{p},t) \,,
\eeq
while for the thermal partons we explicitly account
for their spectral functions, $\rho_i(\nu,\mathbf q)$, leading to
\beq
\begin{aligned}
G_i^<(q) &= \mp i (2\pi)\rho_i(\nu,\mathbf q)\,f_i^<(\nu), \\
G_i^>(q) &= -i(2\pi)\rho_i(\nu,\mathbf q)\,f_i^>(\nu),
\end{aligned}
\eeq
where $f_i^<(\nu)=f_i(\nu)$ and $f_i^>(\nu)=1\pm f_i(\nu)$
are the occupation and Bose-enhancement/Pauli-blocking factors,
respectively.
Substituting these expressions together with Eq.~\eqref{eq:selfenergies} into Eq.~\eqref{eq:baymeq}, the gain and loss terms for scattering in/out of a momentum state $p$ become
\begin{align}
\int\dd\omega\,i\Sigma_Q^<(p)G_Q^>(p,t)
&=i\int\frac{\dd^3\mathbf{k}}{(2\pi)^3}
w(\mathbf{p+k},\mathbf{k})f_Q(\mathbf{p+k},t),
\nonumber\\
\int\dd\omega\,i\Sigma_Q^>(p)G_Q^<(p,t)
&=i\int\frac{\dd^3\mathbf{k}}{(2\pi)^3}
w(\mathbf{p},\mathbf{k})f_Q(\mathbf{p},t).
\label{eq:selfenergytow}
\end{align}
Here 
$\mathbf k=\mathbf p-\mathbf p'$ is the three-momentum lost by the heavy quark.
Interchanging the initial and final states for the gain term in the lesser self-energy and using microscopic reversibility,
$|T_{Qi}(p,q\vert p',q')|^2=|T_{Qi}(p',q'\vert p,q)|^2$, yields
\begin{align}
\label{eq:KB}
&\frac{\partial}{\partial t}f_Q(\textbf{p},t)=
\nonumber\\
&\int \frac{\dd^3\textbf{k}}{(2\pi)^3} 
\Bigr[w(\textbf{p+k},\textbf{k})f_Q(\textbf{p+k},t)-w(\textbf{p},\textbf{k})f_Q(\textbf{p},t)\Bigr] \ .
\end{align}
The differential transition rate 
for a heavy quark with momentum $\mathbf{p}$ to lose momentum
$\mathbf{k}$ is given by
{\begin{align}
&w(\mathbf{p},\mathbf{k})
=\sum_{i=q,\bar q,g}
\int \frac{\dd\nu\,\dd^3\mathbf{q}}{(2\pi)^3}
\frac{\dd\nu'\,\dd^3\mathbf{q}'}{(2\pi)^3}
\left|T_{Qi}(p,q\vert p',q')\right|^2
\nonumber\\
&\qquad\times
(2\pi)^4
\delta^{(4)}(p+q-p'-q')
\rho_i(\nu,\mathbf{q})\rho_i(\nu',\mathbf{q'})
\nonumber\\
&\qquad\times
f_i(\nu)\left[1\pm f_i(\nu')\right]
\left[1-f_Q(E_Q({\mathbf p'}))\right]\,.
\label{eq:wrate}
\end{align}}
Detailed balance is recovered when the thermal factors are
evaluated with the equilibrium distributions $f_i^{\rm eq}$ and
$f_Q^{\rm eq}$:  
using energy conservation, 
\begin{align}
&f_Q^{\rm eq}(E_Q({\mathbf p}))f_i^{\rm eq}(\nu)
\bigl[1-f_Q^{\rm eq}(E_Q({\mathbf p'}))\bigr]
\bigl[1\pm f_i^{\rm eq}(\nu')\bigr]
\nonumber\\
&\quad=f_Q^{\rm eq}(E_Q({\mathbf p'}))f_i^{\rm eq}(\nu')
\bigl[1-f_Q^{\rm eq}(E_Q({\mathbf p}))\bigr]
\bigl[1\pm f_i^{\rm eq}(\nu)\bigr],
\label{eq:detailedbalance}
\end{align}
together with microscopic reversibility of the $T$-matrix, one arrives at
\begin{equation}
w(\mathbf p,\mathbf k)f_Q^{\rm eq}(E_Q({\mathbf p}))
=w(\mathbf p-\mathbf k,-\mathbf k)
f_Q^{\rm eq}(E_Q({\mathbf p-\mathbf k})) \, , 
\end{equation}
\ie, the gain and loss terms cancel for
$f_Q(\mathbf p,t)=f_Q^{\rm eq}(E_Q({\mathbf p}))$ and the thermal HQ
distribution becomes a stationary solution of the transport equation.
\subsection{Direct numerical solution of the KB equation}
\label{ssec:direct}
In a homogeneous, stationary, and isotropic medium, rotational
invariance implies that the transition rate $w$ depends only on
the momentum magnitudes $p$ and $k$ of the HQ and the momentum
transfer, respectively, and the angle, $\theta_{pk}$, between them,
\begin{equation}
w(\mathbf{p},\mathbf{k})=w(p,k,\cos\theta_{pk}) \ .
\end{equation}
We discretize the HQ momentum magnitude into $N$ bins, with
bin centers $p_i$ and widths $\Delta p_i$, and define the
distribution vector
$\mathbf{f}(t)=[f(p_1,t),f(p_2,t),\ldots,f(p_N,t)]^T$.
Equation~\eqref{eq:KB} can then be written in matrix form as
\begin{equation}
\dot{\mathbf f}(t)=\mathbf L\mathbf f(t) \ ,
\end{equation}
where $\mathbf L$ encodes the transition rates via off-diagonal elements ($i\neq j$) from bin $j$ into bin $i$,
\begin{equation}
L_{ij} = \Delta p_j \frac{p_j}{4\pi^2 p_i}
\int\limits_{|p_j-p_i|}^{p_j+p_i}
k\,\dd k\,
w\!\left(
p_j,k,
\frac{p_j^2+k^2-p_i^2}{2p_jk}
\right)  \ .
\end{equation}
The diagonal elements account for the loss term,
\begin{equation}
L_{ii}=-\frac{1}{4\pi^2} \int\limits_0^\infty k^2\,\dd k
\int\limits_{-1}^{1}\dd\mu \, w(p_i,k,\mu) \ .
\end{equation}
Since $\mathbf L$ is time independent for a medium at constant temperature, the formal solution is
\begin{equation}
\mathbf f(t)=e^{\mathbf L t}\mathbf f(0) \ .
\end{equation}
The time evolution of the HQ distribution is obtained by
numerically evaluating the matrix exponential and applying it
to the discretized initial momentum distribution.
\subsection{Test-particle method}
\label{ssec:test}

The test-particle method treats HQ evolution as a sequence of individual microscopic scatterings~\cite{GILLESPIE1976403}, providing a stochastic realization of Eq.~\eqref{eq:KB}, analogous to stochastic Boltzmann implementations of HQ transport~\cite{Gossiaux:2008jv,Das:2013kea,Ke:2018tsh}.
The HQ distribution is represented by an ensemble of trajectories,
\begin{equation}
f_Q(\mathbf p,t)
= \sum_{a=1}^{N_{\rm test}}\omega_a
\delta^{(3)}\!\left(\mathbf p-\mathbf p_a(t)\right)\,,
\end{equation}
where $\omega_a$ is the statistical weight of test particle $a$. 
Each test particle propagates freely between successive scatterings.
The total scattering rate $\Gamma(\mathbf{p})$ for a test particle with momentum $\mathbf p$ is given by
\begin{equation}
    \Gamma(\mathbf{p}) = \int \frac{\dd^3k}{(2\pi)^3 } w(\mathbf p,\mathbf{k})\,.
    \label{eq:test-particle-rate}
\end{equation}
The waiting time $\Delta t$ until the next scattering is sampled as~\cite{GILLESPIE1976403}
\begin{equation}
\Delta t
=
-\frac{\ln U}{\Gamma(\mathbf p)}\,,
\label{eq:deltat}
\end{equation}
where $U$ is uniformly distributed in $(0,1)$.
At each scattering, the momentum transfer $\mathbf k$ is sampled
with a probability proportional to the differential transition rate $w(\mathbf p,\mathbf k)$.
The particle momentum is then updated according to the sampled
momentum transfer, and the procedure is repeated with a new waiting
time determined by the updated scattering rate. 
\subsection{Fokker-Planck equation}
\label{ssec:FP}
When the typical momentum transfer $\mathbf{k}$ is small, the gain term in
Eq.~\eqref{eq:KB} can be expanded in a Taylor series,
\begin{align}
&w(\mathbf p+\mathbf k,\mathbf k)f_Q(\mathbf p+\mathbf k,t)
\nonumber\\
&=
w(\mathbf p,\mathbf k)f_Q(\mathbf p,t)
+k_i\frac{\partial}{\partial p_i}
\left[w(\mathbf p,\mathbf k)f_Q(\mathbf p,t)\right]
\nonumber\\
&\quad
+\frac12 k_i k_j
\frac{\partial^2}{\partial p_i\partial p_j}
\left[w(\mathbf p,\mathbf k)f_Q(\mathbf p,t)\right]
+\cdots .
\end{align}
Keeping terms up to second order in $\mathbf{k}$ and substituting into
Eq.~\eqref{eq:KB}, we obtain the FP equation,
\begin{align}
\frac{\partial f_Q}{\partial t}
=
\frac{\partial}{\partial p_i}
\left[
A_i(\mathbf p)f_Q
+
\frac{\partial}{\partial p_j}
\left(B_{ij}(\mathbf p)f_Q\right)
\right],
\end{align}
where the transport coefficients are the first two moments of the transition
rate,
\begin{align}
A_i(\mathbf p)
&=
\int\frac{\dd^3\mathbf{k}}{(2\pi)^3}
w(\mathbf p,\mathbf k)k_i ,
\\
B_{ij}(\mathbf p)
&=
\frac12
\int\frac{\dd^3\mathbf{k}}{(2\pi)^3}
w(\mathbf p,\mathbf k)k_i k_j .
\end{align}

In the local rest frame of the medium, the drag coefficient $A(p)$ is defined through the relation 
\begin{equation}
    A_i(\mathbf p) = A(p)p_i ,
\end{equation}
and 
\begin{equation}
A(p)=\int \frac{\dd^3\textbf{k}}{(2\pi)^3} w(\textbf{p},\textbf{k})\frac{\mathbf{p}\cdot \mathbf k}{p^2}\,.
\end{equation}
The FP equation can be realized in Langevin simulations, 
\begin{align}
\dd\mathbf{x}
&=\frac{\mathbf p}{E_Q}\dd t ,
\\
\dd\mathbf p
&=-\gamma(p)\mathbf p\dd t
+\sqrt{2D(|\mathbf p+\dd\mathbf p|)\dd t}\,
\boldsymbol\rho ,
\end{align}
where, \eg,  in the post-point Ito scheme~\cite{He:2013zua} the
friction coefficient takes the form
\begin{align}
\gamma(p)=A(p)+\frac{1}{E_Q}\frac{\partial D}{\partial E_Q} \ ,
\end{align}
and the diffusion coefficient, $D(p)$, is obtained from the Einstein relation, $D(p)=\gamma(p)E_Q(p)T$; $\boldsymbol{\rho}$ denotes a Gaussian random noise.

\section{HQ Transport in QGP at Fixed Temperature}
\label{sec:transport}
 We now turn to comparisons of the FP and KB descriptions of HQ transport. We first benchmark our transport framework by employing pQCD scattering amplitudes with on-shell medium partons to obtain the transition rate $w$ and the drag coefficient $A(p)$. In this limit, the KB collision integral reduces to the Boltzmann collision integral. Following the setup of Ref.~\cite{Rapp:2018qla}, we consider a static thermal medium consisting of massless partons at a fixed temperature of $T=300$ MeV. The QCD coupling is fixed at $\alpha_s=0.4$ and the Debye mass $m_D$ is varied. We find our results to agree with those of Ref.~\cite{Das:2013kea,Rapp:2018qla}, \ie, deviations between the Langevin and Boltzmann descriptions for charm quarks reach several tens of percent and increase with the Debye mass.

\begin{figure}[!t]
    \centering
\includegraphics[width=0.99\linewidth]{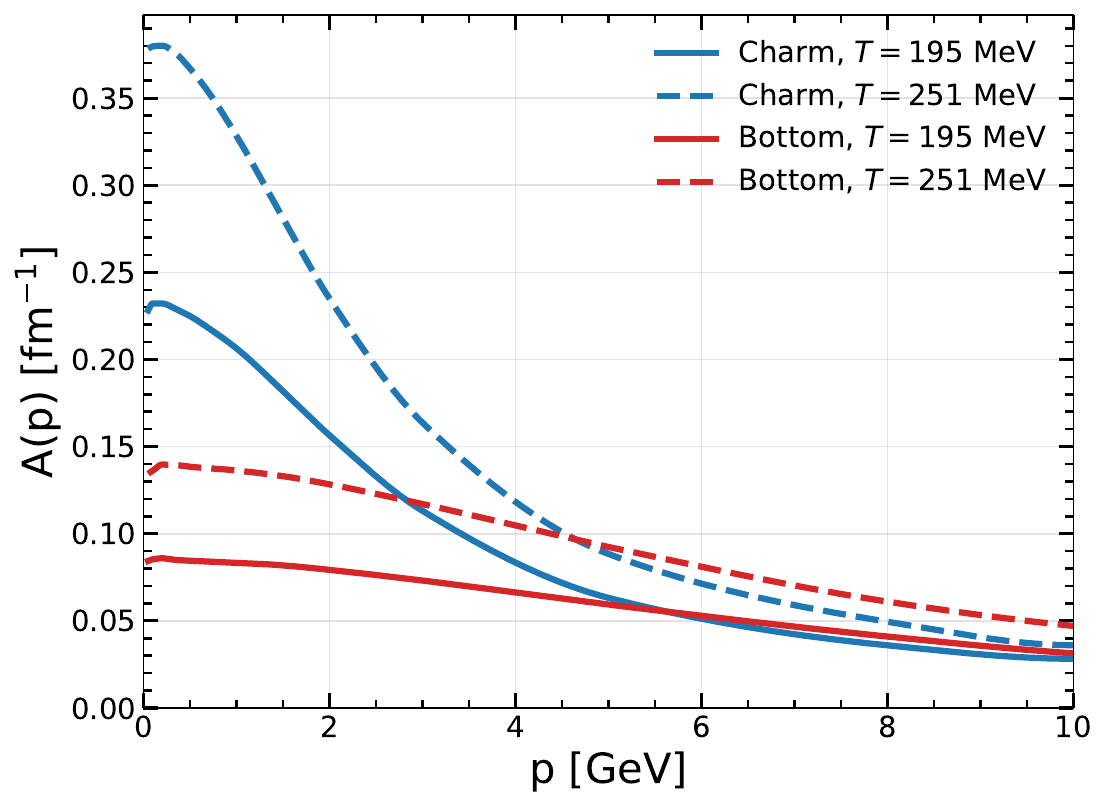}
    \caption{Momentum dependence of the HQ drag coefficient
    $A(p)$ obtained from the in-medium $T$-matrices of Ref.~\cite{Tang:2023tkm}. Blue and red curves show charm and
    bottom quarks, respectively; solid (dashed) curves correspond to
    $T$=195(251)\,MeV.}
    \label{fig:A(p)}
\end{figure}

For our main results we employ nonperturbative interactions with off-shell medium partons, specifically the in-medium $T$-matrix interactions where the thermal-parton spectral functions and HQ transport coefficients (including in-medium HQ masses) are self-consistently computed from a universal input interaction constrained by Wilson line correlators from lattice QCD~\cite{Tang:2023tkm}. 
We  study the evolution of charm and bottom quarks in an infinite,
static QGP at two temperatures, $T=195$ MeV and $T=251$ MeV, and Fig.~\ref{fig:A(p)} shows the pertinent drag coefficients.
For the initial HQ momentum distributions, we use a power-law parameterization of Fixed-Order-Next-to-Leading-logarithm calculations~\cite{Cacciari:2001td} at midrapidity for $pp$ collisions at $\sqrt{s}$=5.02\,TeV, 
\begin{align}
\frac{\dd N}{\dd{p}}\bigg|_{y=0} \propto \frac{p}{(B+p^\alpha)^\beta} \ ,
\end{align}
with fit parameters $B\simeq13.81$, $\alpha\simeq2.15$, and $\beta\simeq2.68$ for charm, and $B\simeq32.88$, $\alpha\simeq1.84$, and $\beta\simeq3.21$ for bottom, in units of GeV for $p$.
%

\begin{figure*}[t]
    \centering
    \includegraphics[width=0.85\linewidth]{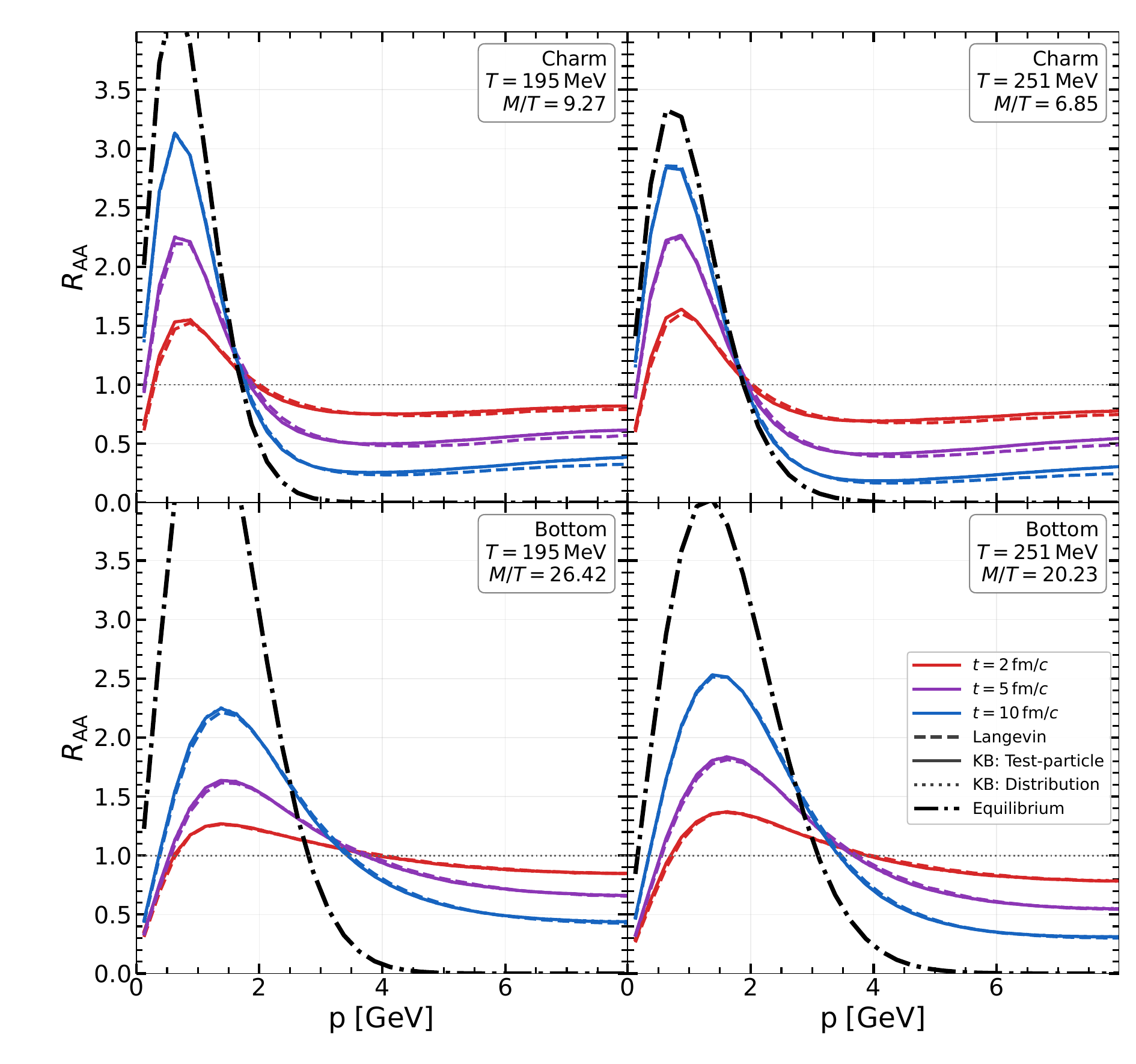}    
    \caption{Nuclear modification factor $\raa(p,t)$ in a static,
    infinite QGP for charm (upper panels) and bottom (lower panels) quarks
    at $T=195$ MeV (left panels) and $T=251$ MeV (right panels); the
    corresponding in-medium mass-to-temperature ratios $M/T$ are given in
    each panel. Colors denote evolution times
    $t=2,5,$ and $10~\mathrm{fm}/c$. Solid and dotted curves are,
    respectively, the test-particle and distribution-level solutions of
    the KB equation, while dashed curves show the
    FP/LV results. The black dash-dotted curves
    indicate the equilibrium limit.}
    \label{fig:KB-FP-p}
\end{figure*}
%
%
The changes in the HQ spectra throughout the transport simulations are quantified by the usual ``nuclear modification factor'' (here for a static medium) as the ratio to their initial spectrum,
\begin{equation}
\raa(p,t) \equiv
\frac{\dd N_Q(p,t)/\dd p}{\dd N_Q(p,0)/\dd p}.
\label{eq}
\end{equation}

%
In Fig.~\ref{fig:KB-FP-p} we depict the $\raa$'s at different snapshots of evolution time up to $t=10$~fm/$c$, representing a typical timescale of the QGP fireball in central Pb+Pb collisions, along with equilibrium distributions at the pertinent temperatures and HQ masses.
We first note that the direct simulation of the KB equation discussed in Sec.~\ref{ssec:direct} closely agrees with the test-particle method of Sec.~\ref{ssec:test} (the dotted lines from the former are not discernible from the solid lines of the latter). For bottom quarks that also holds for the FP results (lower panels in Fig.~\ref{fig:KB-FP-p}), \ie, the 3-momentum transfer expansion leads to excellent agreement with the full result obtained from the KB equation. For charm quarks, for which the $M/T$ ratio is about a factor of 3 smaller than for bottom quarks, the agreement between the full KB and the FP simulations is still excellent up to 3-momenta of about 2 times the mass, while at higher momenta, the FP simulations over-suppress the $\raa$ by up to 10\% at momenta of about 4 times the $c$-quark mass, in the most unfavorable case considered here, \ie, at the highest temperature with $M/T\simeq 7$ and the maximal time of 10\,fm. In practice, this region is  far above the equilibrium limit and likely already dominated by radiative interactions which are not diffusive. We also note that at lower momenta, recombination will add significant modifications in the transition to $D$-meson spectra which will further mitigate the small deviations of the FP simulation from the KB one. 
%

Our results are quite different from recent simulations in a Kolmogorov equation with transport coefficients obtained from ${\cal N}$=4 supersymmetric
Yang-Mills theory using gauge-gravity duality for a strongly coupled QFT, where large deviations from the FP approximation were found for $b$-quarks with momenta larger than their mass~\cite{Rajagopal:2026urq}. Our main contender for this difference is that the remnants of the confining force in the potential underlying the $T$-matrix, which are the main agent of the sQGP properties, imply much softer momentum transfer distributions than the SYM interactions. In fact, our results show even better agreement than the earlier pQCD studies, probably due to the $1/k^4$ behavior of the string interaction (vs.~$1/k^2$ in pQCD), in conjunction with a significantly smaller screening mass.


\section{Conclusions}
\label{sec:concl}


We have developed a transport framework based on Kadanoff-Baym equations which enables HQ simulations that retain both the full 3-momentum transfer and quantum properties of a surrounding medium in microscopically calculated transition rates. Specifically, we have employed thermodynamic $T$-matrix interactions self-consistently obtained from broad spectral functions of thermal partons, as is characteristic of sQGP.
After corroborating our KB setup with two simulation strategies for HQ transport which closely agree, we have compared these results, obtained in a QGP at fixed temperature, to Fokker-Planck simulations with the same off-shell properties encoded in the transport coefficients but expanded in momentum transfer. Excellent agreement for bottom and charm quark $\raa$'s up to momenta of at least twice the mass (even higher for bottom) has been found, lending quantitative support for their Brownian motion behavior in the sQGP. 
We have conjectured that the robustness of the FP approximation is related to the particularly soft nature of the (remnants of the) string force that survives in the sQGP based on recent lattice-QCD constraints. A more 
detailed study will be conducted in future work.

\section*{Acknowledgments}
This work is supported by the Department of Energy via the Topical
Collaboration in Nuclear Theory on \textit{Heavy-Flavor
Theory (HEFTY) for QCD Matter} under award no. DE-SC0023547, 
and by the U.S. National Science Foundation under grant no. 2514775.
\bibliographystyle{elsarticle-num}
\bibliography{KB} 
\end{document}